\documentclass{iopjournal}
\usepackage{lineno,hyperref}
\usepackage[cp1251]{inputenc}
\usepackage[numbers]{natbib}
\usepackage{xcolor}
\usepackage{latexsym,amsmath,amssymb}
\usepackage{amsbsy,graphicx}
\usepackage{epstopdf}
\usepackage{epsfig}

\begin{document}

\articletype{paper} 

\title{Transverse Collective Dynamics in Iron Melt Near the Melting Point}

\author{Bulat N. Galimzyanov$^{1,2}$\,\orcid{0000-0002-1160-5748},
        Anatolii V. Mokshin$^{1,2,*}$\,\orcid{0000-0003-2919-864X}}

\affil{$^1$Kazan Federal University, Institute of Physics, Kazan, Russia}

\affil{$^2$Udmurt Federal Research Center of the Ural Branch of the Russian Academy of Sciences, Izhevsk, Russia}

\affil{$^*$Author to whom any correspondence should be addressed.}

\email{anatolii.mokshin@mail.ru}


\begin{abstract}
The transverse collective dynamics of particles in iron melt at the temperature $T=1823$\,K is described within the framework of the self-consistent relaxation theory, with the results showing agreement with original molecular dynamics simulations. It is established that the theory correctly reproduces all features of the transverse current spectral density $C_T(k,\omega)$ and the dispersion relation $\omega_T(k)$ for transverse collective excitations (shear waves) over a wide range of wavenumbers, including the low-wavenumber range with the $k$-gap, where these wave are absent. The propagation velocity $c_s^{(T)}$ and the attenuation coefficient $\Gamma^{(T)}$ of shear waves, as well as the effective shear modulus $G$ are determined. Attention is drawn to existence of the characteristic spatial scales that can be associated with a transition region near the $k$-gap, where shear acoustic waves are only weakly manifested.
\end{abstract}

\section{Introduction}

A characteristic feature of liquids, distinguishing them from crystalline and amorphous solids, is the absence of shear rigidity. Consequently, sound propagation in liquids is known to occur via longitudinal waves. Shear waves exist in liquids, but they manifest only at microscopic spatial scales limited by the range of effective interparticle interaction. In single-component atomistic melts, such as pure metal melts or liquefied inert gases, the characteristic spatial scale of shear waves is on the order of a few nanometers, while the temporal scale is in the picosecond range. Furthermore, while two transverse sound waves arise in crystals, only one transverse mode appears in liquids due to their isotropy~\cite{Frenkel1947,Zwanzig_2001,Hansen_2006,Trachenko_book,Mokshin_TMF,Mokshin_PRB_2020}.

Inelastic neutron and X-ray scattering experiments provide comprehensive information on longitudinal collective excitations associated with atomic dynamics in liquids. The dynamic structure factor $S(k,\omega)$ spectra measured in these experiments at finite wave numbers $k$'s can contain a response from transverse collective excitations. This response typically manifests in the $S(k,\omega)$ spectra as detectable features in the terahertz frequency range between the central Rayleigh peak ($\omega=0$) and the high-frequency Brillouin peak ($\omega_c \neq 0$)~\cite{Egelstaff1967,Burkel1994,Scopigno_2000,Hosokawa_2015,Hosokawa_2013,Novikov_Ga}.
On the other hand, detailed information on the propagation of transverse collective excitations in liquids can be obtained using molecular dynamics (MD) simulations~\cite{Hansen_2006,Daan_Frenkel2002}. Specifically, for a liquid under study, the dispersion relation $\omega_T(k)$ of shear waves can be determined, as well as the width of the $k$-gap, which characterizes the boundary between typical liquid-like collective particle dynamics with
$\omega_T(k)=0$ and solid-like one with $\omega_T(k) \neq 0$. Furthermore, there are a number of theoretical models describing various features of transverse dynamics. Among these, one can mention the viscoelastic model~\cite{Copley_Lovesey_1975}, the quasi-phonon model~\cite{Trachenko_book,Mokshin_PRB_2020,Baggioli_Trachenko_2020,Trachenko_Brazhkin_2016}, generalized collective modes~\cite{Bryk_Ruocco_2013}, and the self-consistent relaxation theory (SCRT)~\cite{Mokshin_TMF,Mokshin_JPCM}.

Recent studies have provided indirect experimental indications for transverse collective excitations in liquid metals, including iron, copper and zinc, using inelastic X-ray scattering (IXS)~\cite{Hosokawa_2015}. In particular, in liquid iron, these excitations were found to have a lifetime of approximately $0.45$~ps and a propagation length of about~$0.85$~nm, suggesting a possible relation with transient local atomic structures.  MD simulations have investigated the excitation spectra of liquid iron over extended temperature and  pressure conditions~\cite{Bryk_2012,Fomin_2014,Fomin_2017,Gonzalez_Fe}. In particular, first-principles MD simulations reveal transverse modes in collective dynamics and their pressure-dependent dispersion.  Despite this progress, the microscopic origin of the transverse collective excitations in equilibrium liquids remain insufficiently understood. In particular, the availability of experimental estimates for the dispersion of the transverse mode and other related characteristics raises significant interest to iron melt, as it allows for the direct testing of a theory or theoretical model.

In the present work, we present the results of a detailed study of the transverse collective particle dynamics in  equilibrium iron melt at the temperature $T=1823$~K and compare these results with the data from the experimental study. It is shown that the SCRT reproduces all the features of the  transverse current spectral density $C_{T}(k,\omega)$ in the range of wavenumbers that are recorded by MD simulations. In particular, the theory reproduces the dispersion relation $\omega_T(k)$  and correctly estimates the width of the $k$-gap. Particular attention is given to existence of the spatial scales that distinguish the regime of typical liquid-like collective dynamics from the microscopic scales where solid-like collective dynamics manifest.

\section{Regimes of transverse collective dynamics \label{sec: regimes}}

The transverse current spectral density $C_T(k,\omega)$ is a physical characteristic of collective particle dynamics occurring across various spatial and temporal scales in a liquid. By analyzing the shape of the $C_T(k,\omega)$-spectra over a range of wavenumbers from the long-wavelength limit $k \to 0$ toward higher values of $k$ one can directly determine the dispersion relation $\omega_T(k)$ for transverse acoustic waves. Namely, the dispersion $\omega_T(k)$ can be quantitatively retrieved from positions of the high-frequency peak in the $C_T(k,\omega)$ spectra at various values of $k$. Furthermore, this allows for the estimation of the transverse sound velocity~$c_s^{(T)}$ and the attenuation coefficient~$\Gamma^{(T)}$.

Several  regimes associated with the spatial scales can be identified in the transverse collective dynamics~\cite{Mokshin_TMF,Trachenko_Brazhkin_2016,Murase_1972,Guarini_PRE_2023,Goree_PRE_2012,G_M_PNAS_2010,Wax_Mocchetti_JPCM_2023,Bryk_Mryglod_PRE_2000,Trachenko_PRE_2017,Bryk_PM_2020}. These regimes are determined by specific features of the spectral density $C_T(k,\omega)$ [see Fig.~\ref{fig_1}(a)] and the dispersion relation $\omega_{T}(k)$ [Fig.~\ref{fig_1}(b)]:
\begin{figure}[ht]
	\centering
	\includegraphics[width=15.0cm]{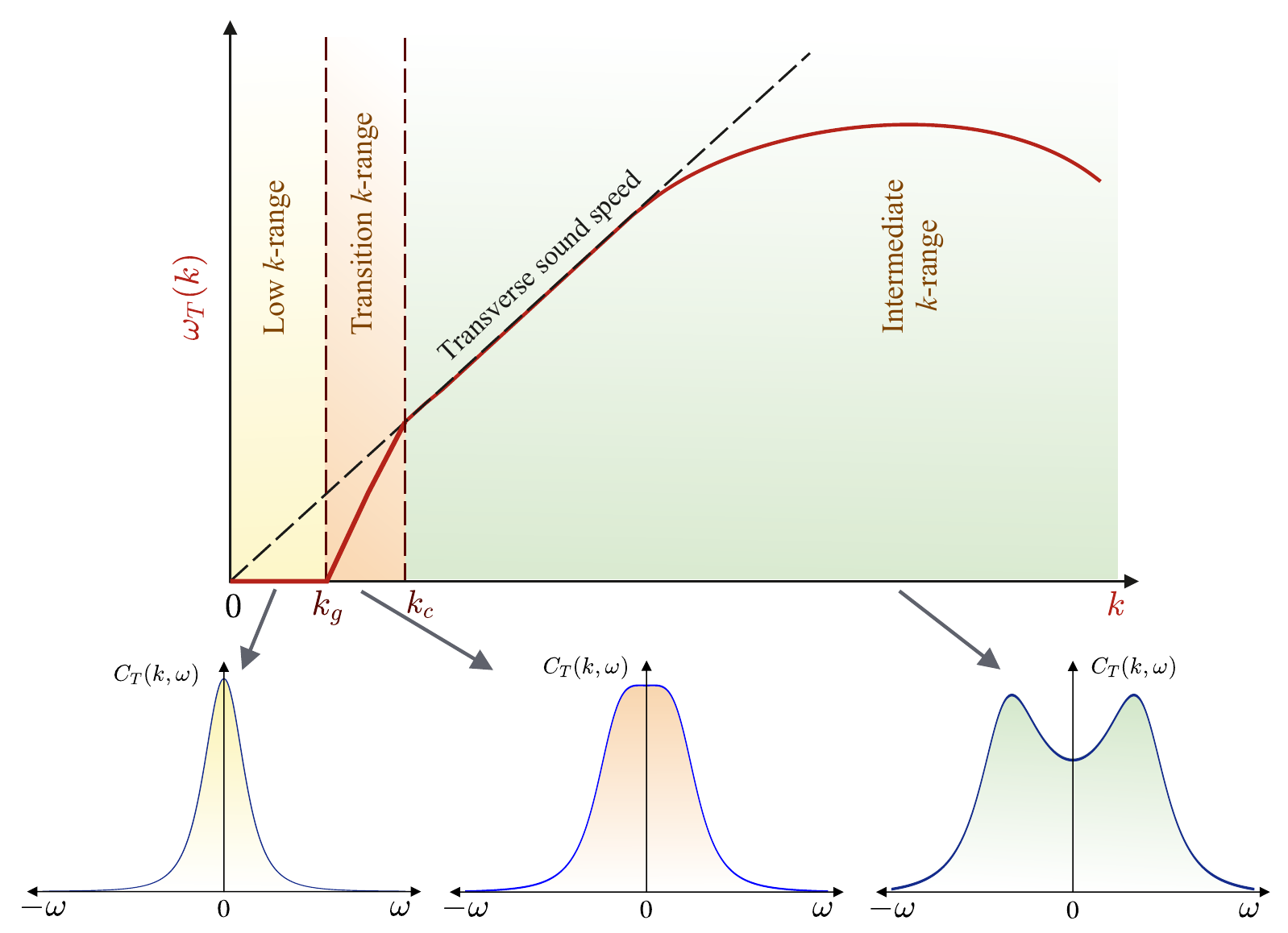}
	\caption{Schematic representation of various regimes in the transverse collective dynamics of particles in a liquid, as manifested in the dispersion relation $\omega_{T}(k)$ and the transverse current spectral density $C_{T}(k,\omega)$.}
\label{fig_1}
\end{figure}

\begin{itemize}
\item \textit{Low $k$-range and $k$-gap}. This is the low-wavenumber range, $0 < k \leq k_g$, where $k_g$ is the width of the $k$-gap in the dispersion relation~\cite{Copley_Lovesey_1975,Yang_Trachenko_PRL_2017,Bryk_JCP_2024,Yoshida}.
    In this regime, typical relaxation dynamics of an equilibrium liquid is observed. Transverse collective excitations are absent; consequently, the dispersion relation is  $\omega_{T}(k)=0$. The spectrum $C_{T}(k,\omega)$ contains only a single central component at $\omega=0$, and, in the hydrodynamic limit ($k \to 0$), its shape is described as
    \begin{equation}
        \lim_{k \to 0} C_{T}(k,\omega) = \frac{1}{\pi} \frac{\nu k^2}{\omega^2 +(\nu k^2)^2},
        \label{eq: hydro_C_T}
    \end{equation}
    where $\nu$ is the kinematic shear viscosity~\cite{Hansen_2006}.

\item \textit{Transition $k$-range}. This is the wavenumber range $k_g < k \leq k_c$. If the value of $k_g$ determines a spatial scale $2 \pi/k_g$, above which there are no signs of high-frequency collective excitations, then the quantity $k_c$ defines the wavenumber at which the dispersion $\omega_{T}(k)$ becomes linear with the respect to $k$.  This is the range of spatial scales, which separates the regimes of typical liquid-like and solid-like collective particle dynamics~\cite{Mokshin_TMF}. Equilibrium liquids do not possess shear stiffness as such, and the manifested shear waves on microscopic scales are due to interparticle interactions. Therefore, in $k$-space, there cannot be an abrupt change between these regimes. Consequently, presence of the transition $k$-range is entirely expected. A width of the $k$-transition range, $\xi = k_c - k_g$, as well as a value of $k_g$ are determined primarily by a character of interparticle interaction and also depend on thermodynamic conditions. It appears that both the gap width $k_g$ and the width $\xi$ of the transition $k$-range increase with temperature and decrease with density. At sufficiently high temperatures or low densities, shear waves may disappear entirely~\cite{Yang_Trachenko_PRL_2017,Brazhkin_Trachenko_2019}. The spectral density $C_{T}(k,\omega)$ has a shape formed by two symmetric, merging maxima.

\item \textit{Intermediate $k$-range}. This range of the wavenumbers, $k > k_c$, corresponds to the spatial scales over which an \textit{effective} interparticle interaction extends, and a transverse mode manifests itself in the collective dynamics of particles~\cite{Sjogren1978,Egelstaff_1992}. The spectral density $C_{T}(k,\omega)$ has a minimum at zero frequency $\omega=0$ and two pronounced maxima located at the frequencies $\pm \omega_T(k)$.  At the beginning of this range, the frequency $\omega_T(k)$ depends linearly on the wave number $k$, and extrapolation of the dispersion relation to the low-$k$ limit yields a value of the transverse sound velocity $c_{s}^{(T)}$:
    \[
        \lim_{k \to 0} \omega_T(k) = c_s^{(T)}(k)\, k.
    \]

\end{itemize}

The boundaries between these three regions, determined by $k_g$ and $k_c$, are located within the first pseudo-Brillouin zone: $k_g \leq k_c < k_m/2$, where $k_m$ is the main peak position of the static structure factor $S(k)$. 

\section{Key points of the self-consistent relaxation theory applied to the transverse mode}

The self-consistent relaxation theory provides a description of equilibrium dynamics in liquids across the entire range of wave numbers -- from the long-wavelength limit to the short-wavelength limit -- using dynamic variables related to those of hydrodynamic theory~\cite{Mokshin_TMF,Mokshin_JPCM,TMF_2015,Mokshin_Tkachenko2022}. The principle of reduced description of relaxation processes in liquids, formulated by Bogolyubov~\cite{Bogolyubov_1946}, is incorporated by assuming the comparability of characteristic time scales for non-hydrodynamic variables~\cite{PRE_2001}. The theory adapted for the transverse $(T)$ mode  yields the following expression for the spectral density~\cite{Mokshin_TMF}:
\begin{equation}
    \label{eq_Ckw_theory}
	C_{T}(k,\omega)=\frac{1}{2\pi} \frac{\Delta_{T,\,2}^{2}(k)\Delta_{T,\,3}^{2}(k)} {\Delta_{T,\,4}^{2}(k)-\Delta_{T,\,3}^{2}(k)} \; \frac{\pm\sqrt{4\Delta_{T,\,4}^{2}(k)-\omega^{2}}}{\omega^{4}+\mathcal{B}_{1}^{(T)}(k)\omega^{2}+\mathcal{B}_{2}^{(T)}(k)},
\end{equation}
where
\begin{subequations}
\begin{eqnarray}
\mathcal{B}_1^{(T)}(k) = \frac{\Delta_{T,\;3}^4(k)+\Delta_{T,\;2}^2(k)\Delta_{T,\;3}^2(k)-2\Delta_{T,\;2}^2(k)\Delta_{T,\;4}^2(k)}{\Delta_{T,\;4}^2(k)-\Delta_{T,\;3}^2(k)}, 
\end{eqnarray}
\begin{eqnarray}
\mathcal{B}_2^{(T)}(k) = \frac{\Delta_{T,\;2}^4(k)\Delta_{T,\;4}^2(k)}{\Delta_{T,\;4}^2(k)-\Delta_{T,\;3}^2(k)}. 
\end{eqnarray}
\end{subequations}
In accordance with Eq.~(\ref{eq_Ckw_theory}), the shape of the spectral density $C_{T}(k,\omega)$ is determined entirely by the frequency parameters $\Delta_{T,\,2}^{2}(k)$, $\Delta_{T,\,3}^{2}(k)$ and $\Delta_{T,\,4}^{2}(k)$. These parameters, in turn, are defined in terms of the orthogonal dynamic variables associated with transverse motion:
\begin{equation} \label{eq: set_var}
\textbf{A}_T(k) = \left\{A_{T,1}(k),\; A_{T,2}(k),\; A_{T,3}(k),\; A_{T,4}(k) \right\}.
\end{equation}
Here, the first dynamical variable
\begin{eqnarray} \label{eq: first_variable}
A_{T,1}(k) = j_{k}^{(x)}(t) = \sum_{l=1}^{N} v_{l}^{(x)}(t)\; \mathrm{e}^{-i\mathbf{k}\cdot \mathbf{r}_{l}(t)}
\end{eqnarray}
is the transverse current; $\mathbf{r}_{l}(t)$ is a radius vector that characterizes the trajectory of the $l$-th particle, and $v_{l}^{(x)}$ is the velocity component in a direction orthogonal to the specific direction defined by the wavevector $\mathbf{k}$. Other dynamical variables of the set $\textbf{A}_T(k)$ are defined via the recurrence relation
\begin{eqnarray} \label{eq: variables}
&&A_{T,l+1}(k) = \frac{A_{T,l}(k)}{dt}+ \frac{\left \langle \left | A_{T,l+1}(k) \right |^2 \right \rangle}{\left \langle \left | A_{T,l}(k) \right |^2 \right \rangle} A_{T,l-1}(k), \\
&&l = 1,\; 2,\; 3,...;  \nonumber\\
&&A_{T,0}(k) \equiv 0, \nonumber
\end{eqnarray}
where the angle brackets $\langle \ldots \rangle$ denote an average over a statistical ensemble. So, the basic definition of the frequency parameters is
\begin{equation}
\label{eq: freq_parameters}
\Delta_{T,\;l+1}^{2}(k) =  \frac{\left \langle \left | A_{T,l+1}(k) \right |^2 \right \rangle}{\left \langle \left | A_{T,l}(k) \right |^2 \right \rangle}, \ \ \ l=1,\;2,\;3,\;\ldots.
\end{equation}
Equations~(\ref{eq: first_variable}), (\ref{eq: variables}) and (\ref{eq: freq_parameters}) can be used to determine values of the frequency parameters directly from the configuration data obtained via MD simulations~\cite{Mokshin_JPCM}.

On the other hand, Eq.~(\ref{eq: freq_parameters}) yields expressions for the frequency parameters in terms of microscopic quantities, including the interparticle interaction potential~$u(r)$, the Einstein frequency $\omega_E$, the mean thermal velocity~$\bar{v}_x$ of particles, the particle distribution functions~\cite{Mokshin_TMF,TMF_2015}. Thus, the parameter $\Delta_{T,\;2}^2(k)$ will be given by the following relation:
\begin{equation}
\label{eq: Delta1_micro}
\Delta_{T,\;2}^2(k) = \left ( \frac{k_B T}{m} \right  )^2 k^2 + \omega_E^2 + \frac{\rho}{m} \int \cos(kz) \frac{\partial^2 u(r) }{\partial x^2} g(r)\; d^3 \mathbf{r}.
\end{equation}
Here, $k_B$ is the Boltzmann constant, $T$ is the temperature, $m$ is the particle mass, $\rho$ is the number particle density and $g(r)$ is the radial distribution function of particles, and the coordinate $z$ corresponds to the direction defined by the wavevector~$\mathbf{k}$. Formally, the microscopic expressions for the frequency parameters $\Delta_{T,\;3}^{2}(k)$ and $\Delta_{T,\;4}^{2}(k)$ can also be obtained, and they will contain integral expressions involving the many-particle distribution functions $g_3(\mathbf{r}_1,\mathbf{r}_2)$ and $g_4(\mathbf{r}_1,\mathbf{r}_2,\mathbf{r}_3)$, respectively. These expressions are analytically complex, and their use necessitates defining the distribution functions $g_3(\mathbf{r}_1,\mathbf{r}_2)$ and $g_4(\mathbf{r}_1,\mathbf{r}_2,\mathbf{r}_3)$.

The theory with Eq.~(\ref{eq_Ckw_theory}) for the transverse current spectral density $C_{T}(k,\omega)$ yields the following dispersion relation for the transverse collective excitations:
\begin{subequations}
\label{eq: dispersion}
\begin{equation}
    \label{eq_wT}	
    \omega_{T}(k) = \sqrt{- \frac{\mathcal{B}_{1}^{(T)}(k)}{2}} = \sqrt{\Delta_{T,\,2}^{2}(k)- \frac{1}{2\tau_t^2(k)}} \end{equation}
with the relaxation time $\tau_t(k)$:
\begin{equation}
    \label{eq: tau_t}
    \tau_t^2(k) = \frac{\Delta_{T,\,4}^{2}(k)-\Delta_{T,\,3}^{2}(k)}{\Delta_{T,\,3}^{2}(k) \left[\Delta_{T,\,3}^{2}(k)-\Delta_{T,\,2}^{2}(k)\right]}.
\end{equation}
\end{subequations}
It should be noted that dispersion relation~(\ref{eq: dispersion}) agrees with the solutions obtainable within the framework of the viscoelastic model~\cite{Copley_Lovesey_1975} and the quasi-phonon model of K.~Trachenko and co-authors~\cite{Trachenko_book,Baggioli_Trachenko_2020}. Furthermore, the SCRT provides a specific formula for determining the relaxation time $\tau_t(k)$, which in both of the aforementioned models is treated as a fitting parameter. As follows from Eq.~(\ref{eq: dispersion}), a shape of the dispersion curve $\omega_{T}(k)$ is determined by the $k$-dependence of the three frequency parameters. In the region of wavenumbers $k \in [0;\, k_m/2]$, the frequency parameters increase with wavenumber $k$, and the function $\omega_{T}(k)$ is generally characterized by a non-negative slope~\cite{TMF_2015}.

Relation~(\ref{eq: dispersion}) indicates the possible presence of the $k$-gap in the dispersion $\omega_{T}(k)$ over a range of wavenumbers bounded by $k_g$.  As seen from Eq.~(\ref{eq: dispersion}), the quantity $k_g$ that determines the width of the $k$-gap corresponds to a wavenumber for which the following condition holds:
\begin{subequations} \label{eq: k_g}
\begin{equation}
    \mathcal{B}_{1}^{(T)}(k=k_g) = 0,
\end{equation}
that is equivalent to
\begin{equation}
    \Delta_{T,\,2}^{2}(k_g) =  \frac{1}{2\tau_t^2(k_g)};
\end{equation}
\end{subequations}
and where the $k$-dependence of $\mathcal{B}_{1}^{(T)}(k)$ changes sign at $k=k_g$.
The upper boundary of the transition region, i.e. the quantity $k_c$, is directly determined from the condition for the dispersion $\omega_T(k)$:
\begin{equation}
    \label{eq: k_c}
    \left. \frac{d^2 \omega_T(k)}{dk^2} \right |_{k \geq k_c,\ k>k_g} = 0,
\end{equation}
Condition (\ref{eq: k_c}) can be evaluated with relation~(\ref{eq: dispersion}) for $\omega_T(k)$ when the frequency parameters are known.

Furthermore, within the framework of the SCRT, the shear viscosity $\nu$,  the velocity $c_{s}^{(T)}$ and the attenuation coefficient $\Gamma^{(T)}$ of shear waves can be estimated as follows~\cite{Mokshin_TMF}:
\begin{equation}
    \label{eq: shear_visc}
    \nu k^2 = \lim_{k \to 0} \frac{\Delta_{T,\;2}^2(k)}{\sqrt{\Delta_{T,\;3}^2(k)-\Delta_{T,\;2}^2(k)}},
\end{equation}
\begin{equation}\label{eq: c_T}
	c_{s}^{(T)} k = \lim_{k \to 0}  \sqrt{\frac{2\Delta_{T,\,2}^{2}(k)\Delta_{T,\,4}^{2}(k)} {2\Delta_{T,\,4}^{2}(k)-\Delta_{T,\,3}^{2}(k)}}
\end{equation}
and
\begin{equation}\label{eq: G_T}
    \Gamma^{(T)}k^2 = \lim_{k \to 0} \frac{\Delta_{T,\,3}^{2}(k)\sqrt{\Delta_{T,\,4}^{2}(k)}}{2\Delta_{T,\,4}^{2}(k)-\Delta_{T,\,3}^{2}(k)}.
\end{equation}
The propagation of transverse waves is limited to microscopic spatial scales and does not extend to scales larger than $2 \pi / k_g$. Consequently, both the characteristics of these waves -- the velocity~$c_{s}^{(T)}$ and the attenuation coefficient~$\Gamma^{(T)}$ -- are not truly macroscopic parameters, but should be considered as generalized parameters characterizing the physical properties of the microscopic collective dynamics of particles, as is done in generalized hydrodynamics~\cite{Copley_Lovesey_1975}. In the hydrodynamic limit, Eq.~(\ref{eq_Ckw_theory}) for the spectral density reduces to the well-known hydrodynamic solution~(\ref{eq: hydro_C_T}), where the shear viscosity coefficient $\nu$ is determined by Eq.~(\ref{eq: shear_visc}).

\begin{figure*}[!ht]
	\centering
	\includegraphics[width=13.0cm]{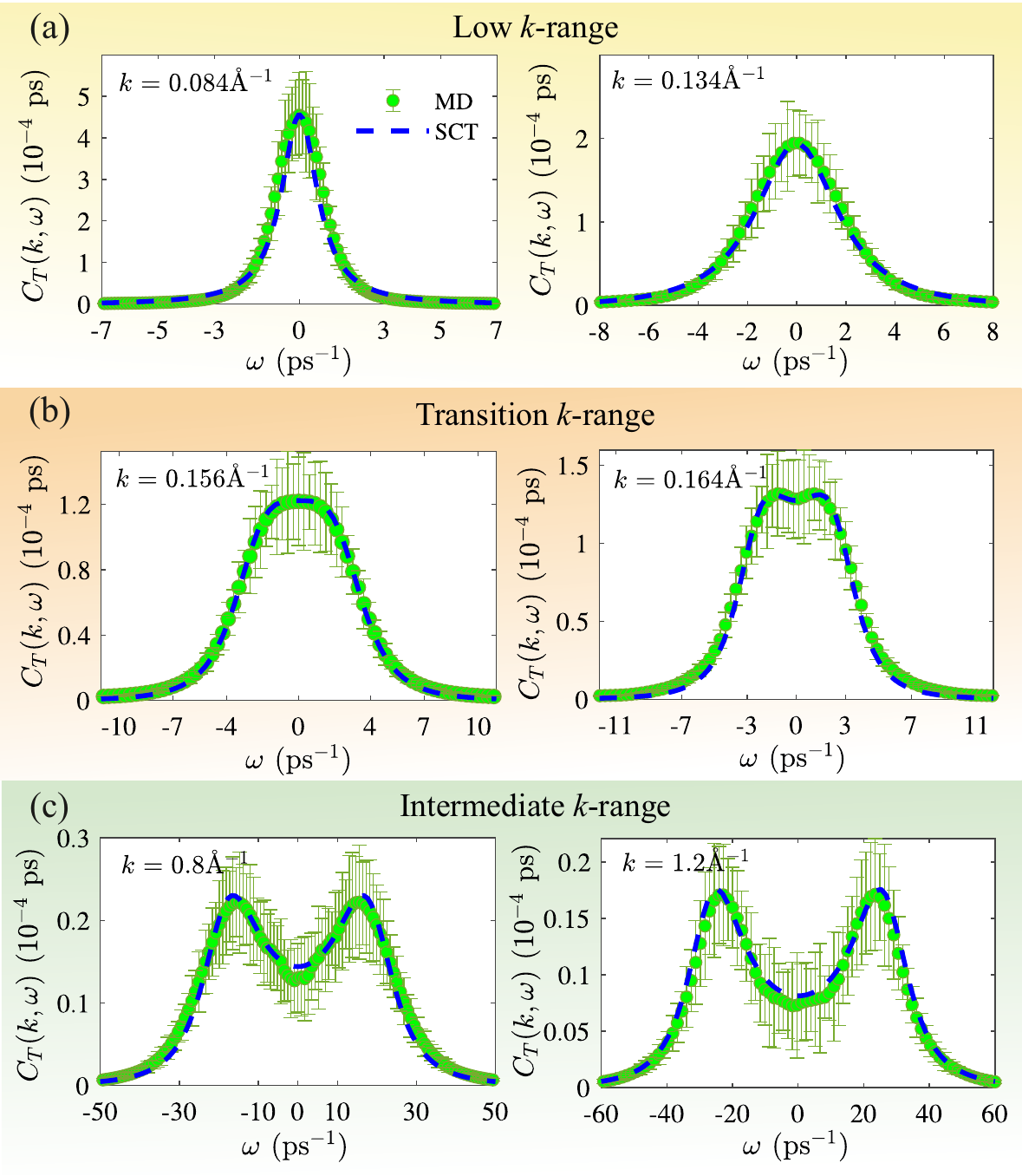}
	\caption{Transverse current spectral density $C_{T}(k,\omega)$ in molten iron at the temperature $T=1823$~K; each panel shows the resulting spectrum for a fixed value of the wavenumber $k$. The colored frames indicate the correspondence to different regimes: low $k$ region, transition region and intermediate $k$ range. Circles represent the results of MD simulations; dashed curves denote the theoretical results obtained using Eq.~(\ref{eq_Ckw_theory}).}
\label{fig_2}
\end{figure*}
\begin{figure}[!ht]
 	\centering
 	\includegraphics[width=10.5cm]{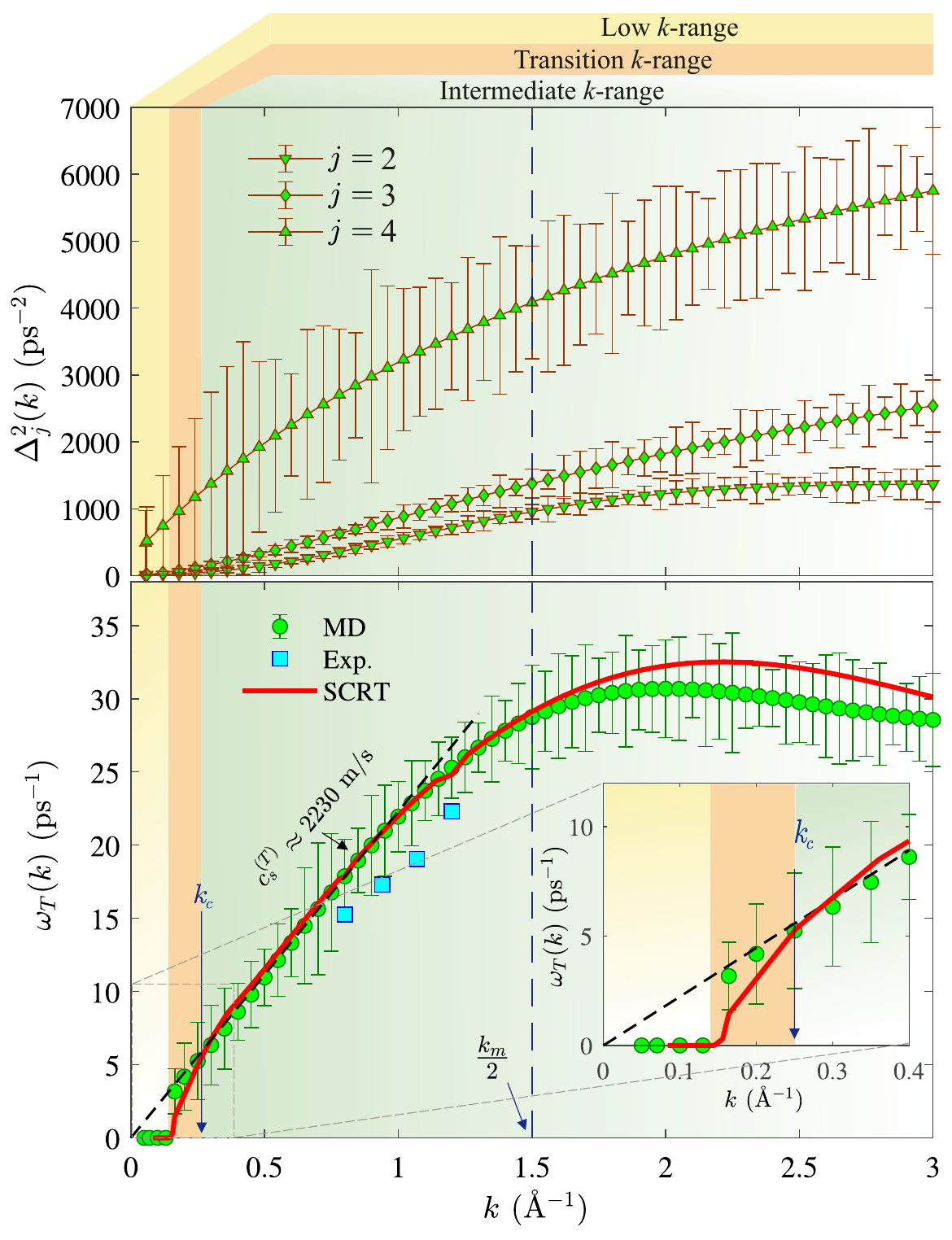}
 	\caption{(a) Frequency relaxation parameters $\Delta_{T,\,2}^{2}(k)$, $\Delta_{T,\,3}^{2}(k)$ and $\Delta_{T,\,4}^{2}(k)$ calculated based on MD simulation configuration data. (b)~Dispersion relation $\omega_{T}(k)$. The circular markers denote MD simulation results. The squared markers denote empirical data from Ref.~\cite{Hosokawa_2015}. The solid curve represents the theoretical result obtained using Eq.~(\ref{eq_wT}). The dashed line represents the result of extrapolation to the hydrodynamic limit by the linear function $\omega_{T}(k)=c_{s}^{(T)}k$. The vertical dashed line displays the boundary of the first pseudo-Brillouin zone at the wavenumber $k_m/2$, where $k_m = 3.0$\AA$^{-1}$ is the main peak position of the static structure factor $S(k)$.}
 \label{fig_3}
\end{figure}

\section{Theoretical and simulation results}

\subsection{Details of molecular dynamics simulations}

An equilibrium iron melt was considered at the temperature $T=1823$~K that is slightly above the melting temperature $T_{m}=1810$~K (with the mass density $\rho=7020$~kg/m$^3$). MD simulations were performed with the package LAMMPS for a cubic cell containing $N=32\,000$ atoms, to which periodic boundary conditions were applied. The interparticle interaction was defined by an EAM-type potential proposed by Zhou and co-workers~\cite{Zhou_2004}. This potential correctly reproduces several physical properties of the iron melt near the melting temperature and provides the best agreement with experimental X-ray diffraction data~\cite{Hoyer_2002,Asadi_2015}.  The equations of motion were integrated with the time step $0.001$~ps.
For each $i$-th iron atom, configuration arrays were obtained containing the coordinates $\{x_i(t),$ $y_i(t),z_i(t)\}$, as well as the velocity components $\{v_i^{(x)}(t),v_i^{(y)}(t),v_i^{(z)}(t)\}$ and the acceleration components $\{a_i^{(x)}(t),a_i^{(y)}(t),a_i^{(z)}(t)\}$ of all particles at various time moments; $i=1,\,2,\,\ldots,\, N$. Based on the configuration data, the transverse current spectral density $C_{T}(k,\omega)$ as well as the frequency parameters $\Delta_{T,\,2}^{2}(k)$, $\Delta_{T,\,3}^{2}(k)$ and $\Delta_{T,\,4}^{2}(k)$ were determined for the wavenumber range $0.084$~\AA$^{-1}\leq k \leq 3.0$~\AA$^{-1}$. The transverse current spectra were smoothed using a moving-average procedure, with the window width varying from $0.2$~ps$^{-1}$ for $k < 0.3$~\AA$^{-1}$ to $3.0$~ps$^{-1}$ at $k = 3.0$~\AA$^{-1}$. The data for dispersion $\omega_T(k)$ were extracted directly from the original noisy transverse current spectra by identifying the frequency intervals containing the peak (maximum) values of the spectra. The center of each such interval was then assigned to the corresponding frequency $\omega_T(k)$ at a given wavenumber $k$, while the width of the interval containing the peak values was used to estimate the confidence interval.

\subsection{Results}

The spectral density $C_T(k,\omega)$ was calculated analytically using expression (\ref{eq_Ckw_theory}) with the frequency parameters $\Delta_{T,\,2}^{2}(k)$, $\Delta_{T,\,3}^{2}(k)$ and $\Delta_{T,\,4}^{2}(k)$ evaluated directly from MD configurations; and no fitting parameters were used. Fig. \ref{fig_2} presents the obtained theoretical spectra at various wavenumbers in comparison with the MD simulation results. The frequency parameters $\Delta_{T,\,2}^{2}(k)$, $\Delta_{T,\,3}^{2}(k)$ and $\Delta_{T,\,4}^{2}(k)$, as well as the dispersion relation $\omega_T(k)$ obtained from MD simulations and SCRT, are shown in Fig. \ref{fig_3}. First and foremost, it should be noted that there is excellent agreement between the theoretical results and the MD simulation results. The SCRT fully reproduces all the features of $C_{T}(k,\omega)$ and  $\omega_T(k)$ that appear in the simulation results.

As can be seen, in the collective particle dynamics within the wavenumber range $0.084$~\AA$^{-1}\leq k \leq 3.0$~\AA$^{-1}$ , three regimes indeed emerge, as mentioned above in Section~\ref{sec: regimes}. From condition~(\ref{eq: k_g}), we find that the size of the low $k$-range is $k_g=0.145 \pm 0.01$~\AA$^{-1}$. Thus, at the wavenumbers $k \leq k_g$, the spectral density $C_T(k,\omega)$ contains only a central component located at zero frequency. The shape of this component is close to Lorentzian and is fully reproduced by expression (\ref{eq_Ckw_theory}). In the dispersion relation for this wavenumber range, the $k$-gap is observed: $\omega_T(k)|_{k \leq k_g} =0$. The considered thermodynamic state of liquid iron is extremely close to the melting point, namely, $T/T_m = 1.007$. As known, the value of $k_g$ increases with temperature~\cite{Yang_Trachenko_PRL_2017}. For this liquid state, it is entirely expected that the dispersion of transverse collective excitations occurs over an extremely wide range of wavenumbers, extending up to $k_g \simeq 0.145$~\AA$^{-1}$. This means that the quasi-solid-state response manifests itself on the length scales up to $43.3$~\AA. Consequently, an effective interparticle interaction, which is not identical to an inherent particle interaction potential $U(r)$, extends to such relatively large scales.
As found in Ref.~\cite{G_M_PNAS_2010} for the case of liquid sodium at $T/T_m = 1.06$ with $T_m=371$~K, the width of the $k$-gap relative to $k_m$ is $k_g \simeq 0.2 k_m$. In our opinion, this is consistent with the result $k_g \simeq 0.05 k_m$ obtained for liquid iron in this study, since the state considered here has a lower temperature, $T/T_m = 1.007$, than that of liquid sodium.

From condition (\ref{eq: k_c}), we find that, for the considered thermodynamic state near the melting point, the upper boundary of the transition $k$-range in terms of wavenumbers is $k_c = 0.255 \pm 0.01$~\AA$^{-1}$. Thus, within the spatial range from $2\pi/k_c \simeq 24.6$~\AA \, to $2 \pi /k_g \simeq 43.3$~\AA, a weak manifestation of transverse collective excitations is observed. The width of this range is about $18.7$~\AA, that is approximately nine effective diameters of an iron atom ($d_{Fe} = 2\pi/k_m \simeq 2.1$~\AA). For higher-temperature thermodynamic states, the width of this $k$-range is expected to be greater.
Quasi-elastic response of the liquid for the $k$-range is weak, that is manifested itself in the specific shape of the spectral density $C_T(k,\omega)$ with two merging maxima. The contour of $C_T(k,\omega)$ is well reproduced by expression (\ref{eq_Ckw_theory}). In the dispersion relation, the frequency $\omega_T(k)$ is observed to increase with $k$, with a linear dependence $\omega_T(k) \simeq c_s^{(T)} k$ being reached only at $k=k_c$. The theoretical curve falls within the confidence interval determined from the simulation results.

\begin{figure}[!ht]
	\centering
	\includegraphics[width=9.0cm]{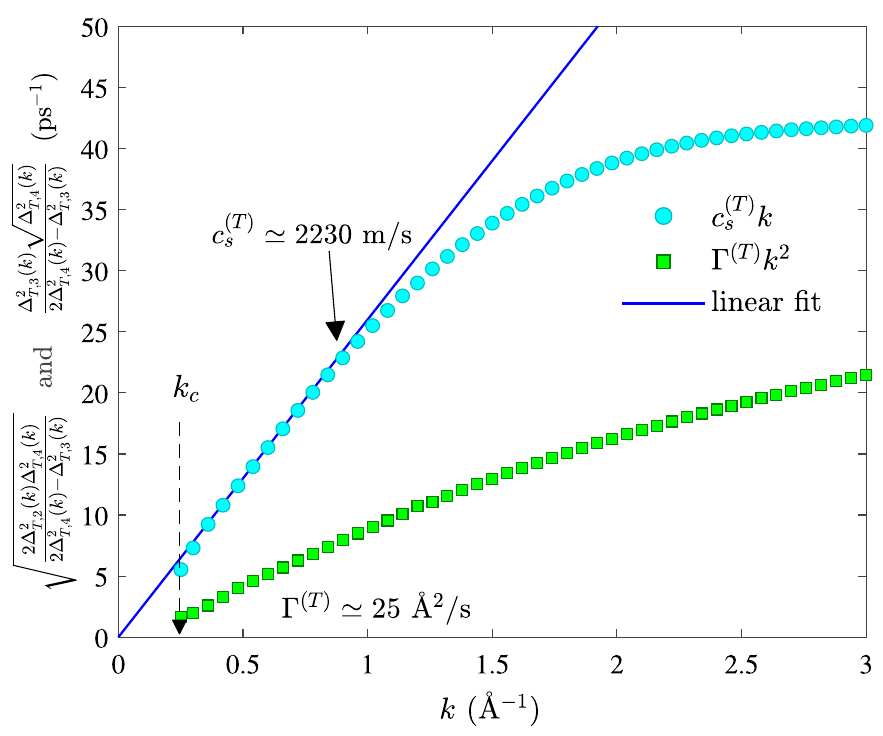}
	\caption{Wavenumber dependence of the theoretical results obtained with Eqs.~(\ref{eq: c_T}) and (\ref{eq: G_T}) used to determine the quantities $c_{s}^{(T)}$ and $\Gamma^{(T)}$.}
\label{fig_4}
\end{figure}

The wavenumbers $k > 0.255 \pm 0.01$~\AA$^{-1}$ correspond to the intermediate $k$-range. Here, the spectral density $C_T(k,\omega)$ contains two components symmetrically located at the frequencies $\pm \omega_T(k)$ , which are also correctly reproduced by expression (\ref{eq_Ckw_theory}). The presence of high-frequency components in the spectral density is a manifestation of pronounced shear waves that arise on spatial scales corresponding to these wavenumbers. As seen in Fig.~\ref{fig_3}, the dispersion relation of these waves, calculated using Eq. (\ref{eq: dispersion}), fully reproduces the MD simulation results. The velocity of the shear waves can be estimated directly from the dispersion relation (Fig.~\ref{fig_4}), as well as within the SCRT framework using Eq. (\ref{eq: c_T}), and is $c_{s}^{(T)}\simeq(2230\pm250)$~m/s.
This sound velocity value turns out to be overestimated compared to the value $c_{s}^{(T)}\simeq 1860$~m/s reported in Ref.~\cite{Hosokawa_2015}. Furthermore, the obtained value for the microscopic shear modulus $G=\rho (c_{s}^{(T)})^{2} \simeq 35 \pm 8$~GPa also appears to be overestimated compared to the value $G \simeq24$~GPa obtained by Hosokawa and coauthors~\cite{Hosokawa_2015}.  In our view, the observed discrepancy in these values is expected. The fact is that both the quantities $c_{s}^{(T)}$ and $G$ were estimated by Hosokawa \textit{et al.} from features of the experimental longitudinal current $C_L(k,\omega)$, where transverse dynamics manifests only as a response. Thus, the shear wave dispersion relation $\omega_T(k)$ reconstructed from the experimentally measured longitudinal current spectral density $C_L(k,\omega)$ exhibits lower values (see Fig.~\ref{fig_3}). Therefore, the values of $c_{s}^{(T)}$ and $G$ derived from $C_L(k,\omega)$ may also be underestimated. Furthermore, the discrepancy in these values stems also from the fact that the experimental estimates were based on the data for the too high wavenumbers, $k \in [0.26,\; 0.4]k_m$, at which a correct extrapolation to the hydrodynamic limit cannot be performed.

The attenuation coefficient $\Gamma^{(T)}$  of shear acoustic waves is a physical characteristic that is quite difficult to quantify experimentally in the case of liquids. Within the framework of SCRT, the value of the attenuation coefficient was determined using Eq.~(\ref{eq: G_T}): $\Gamma^{(T)}\simeq(25\pm2)$~\AA$^{2}$/ps (see Fig.~\ref{fig_4}). This value is comparable with the value $\Gamma^{(T)}\simeq17$~\AA$^{2}$/ps, obtained previously for equilibrium lithium melt~\cite{Mokshin_TMF}.

\section{Conclusions}

The manifestation of a typical quasi-solid mechanical response in equilibrium liquids at microscopic spatial scales is their fundamental property. It may be of significant importance in applied problems related, in particular, to nanofluidics, as well as to the crystallization and amorphization of liquids under nanoconfinement. The only necessary condition for the manifestation of this property in a liquid is the presence of interparticle interaction.

In this work, it is shown that the transverse collective dynamics of particles in liquids can be described within the framework of the self-consistent relaxation theory. Using the example of an equilibrium iron melt near the melting point, it is demonstrated that the theory correctly reproduces molecular dynamics simulation results: the transverse current spectra and the dispersion relation of shear acoustic waves for a wide range of wavenumbers. It reproduces the features of collective particle dynamics for both the generalized hydrodynamic region ($k$-gap region) and the microscopic region, where shear waves manifest. Attention is drawn to the existence of a spatial scale region that separates liquid-like from solid-like collective dynamics.

\section*{Acknowledgments}
\noindent This work was funded by a grant from the Academy of Sciences of the Republic of Tatarstan provided to higher education institutions, scientific and other organizations to support human resource development plans in terms of encouraging their research and academic staff to defend doctoral dissertations and conduct research activities (Agreement No. 12/2025-PD-KFU dated December 22, 2025).

\section*{Data availability statement}
\noindent The data presented in this study are available on Github:
\url{https://github.com/CompPhysRepository/Transverse_Dynamics_Fe}  (accessed on 21 November 2026).

\section*{Author contributions}
\noindent Bulat N. Galimzyanov\orcid{0000-0002-1160-5748}:
\\ Formal analysis, Methodology, Investigation, Writing – review \& editing

\noindent Anatolii V. Mokshin\orcid{0000-0003-2919-864X}:
\\ Conceptualization, Methodology, Investigation, Writing – review \& editing

\section*{Conflicts of interest}
\noindent The authors declare that they have no conflict of interest.


\end{document}